\documentclass[
10pt,superscriptaddress,
amsmath,amssymb,
aps,
prl,
twocolumn,
footinbib,
]{revtex4-2}

\usepackage{amsmath,amsfonts,amsthm,amssymb,mathtools}
\usepackage{bm,xcolor,booktabs,tikz}
\usepackage{microtype}
\usepackage{hyperref}
\definecolor{ink}{HTML}{183B59}
\definecolor{sea}{HTML}{007465}
\definecolor{warm}{HTML}{B44719}
\newcommand{\subt}[1]{\par\textit{#1.}---}

\newcommand{\Psim}{\mathcal P_{\rm sim}}

\IfFileExists{bbold10.tfm}{\usepackage{mathbbol}\let\mbb\mathbb}{\let\mbb\bbfallback}
\definecolor{darkred}  {rgb}{0.5,0,0}
\definecolor{darkblue} {rgb}{0,0,0.5}
\definecolor{darkgreen}{rgb}{0,0.5,0}
\hypersetup{
  colorlinks = true,
  urlcolor  = darkblue,
  linkcolor = darkblue,
  citecolor = darkgreen,
  filecolor = darkred
}
\theoremstyle{definition}
\newtheorem{theorem}{Theorem}
\newtheorem{example}{Example}
\newtheorem{proposition}{Proposition}
\newtheorem{corollary}{Corollary}
\newtheorem{definition}{Definition}
\newtheorem{lemma}{Lemma}
\newtheorem*{remark}{Remark}
\newtheorem{lemmaS}{Lemma}

\newcommand{\msf}{\mathsf}
\newcommand{\mc}{\mathcal}
\newcommand{\classes}[2]{\ensuremath{\mc{#1}\text{--}\mc{#2}}}
\newcommand{\tr}{\textrm{Tr}}
\newcommand{\ket}[1]{|#1\rangle}
\newcommand{\bra}[1]{\langle#1|}

\hypersetup{pdftitle={Exact Locality Bound for Two-Qubit Werner States},pdfauthor={Yujie Zhang, Allen Zang, Xinyi Bai, and Yixiong Chen}}
\newcommand{\yujie}{\color{black}}

\newcommand{\blk}{\color{black}}
\newcommand{\tabeq}[1]{\refstepcounter{equation}\label{#1}(\theequation)}

\begin{document}

\title{Exact Locality Bound for Two-Qubit Werner States}

\author{Yujie Zhang}
\email{yujie4physics@gmail.com}
\affiliation{Institute for Quantum Computing and Department of Physics \& Astronomy, University of Waterloo, Waterloo, Ontario, Canada N2L 3G1}
\affiliation{Perimeter Institute for Theoretical Physics, 31 Caroline Street North, Waterloo, Ontario, Canada N2L 2Y5}

\author{Allen Zang}
\affiliation{Pritzker School of Molecular Engineering, University of Chicago, Chicago, Illinois 60637, USA}

\author{Xinyi Bai}
\affiliation{School of Electrical and Computer Engineering, Cornell University, Ithaca, New York 14853, USA}

\author{Yixiong Chen}
\affiliation{Department of Computer Science, Johns Hopkins University, Baltimore, Maryland 21218, USA}

\begin{abstract}
Whether general quantum measurements can reveal Bell nonlocality in states that are local under projective measurements is a long-standing open question. We prove that they cannot for two-qubit Werner states: a local hidden-variable (LHV) model for arbitrary positive operator-valued measures (POVMs) on both parties exists if and only if the visibility satisfies $v\le 1/K_G(3)$, the exact projective threshold, where $K_G(3)$ is the Grothendieck constant of order three. These are the first entangled states whose nontrivial Bell-locality threshold is proved unchanged under POVMs. Our proof first explicitly lifts any projective LHV model, at the same visibility, to one in which one party performs arbitrary POVMs and even certain nonphysical pseudo-POVMs while the other performs projective measurements. A computer-assisted geometric proof then uses these lifted models to establish the existence of an LHV model for arbitrary POVMs on both parties.
\end{abstract}

\maketitle

Bell's theorem provides one of the sharpest operational distinctions between classical and quantum theories, characterizing correlations that resist any local hidden-variable (LHV) explanation~\cite{Bell1964, Clauser1969}. Bell nonlocality also underpins device-independent protocols, such as key distribution~\cite{Acin2007} and randomness certification~\cite{Pironio2010}, which make no assumptions about the model of the measurement devices.

Determining which quantum states exhibit Bell nonlocality is nontrivial because entanglement and nonlocality are inequivalent resources~\cite{Werner1989, Horodecki2009,Brunner2014}. Together with steering, which lies between them, they form a hierarchy that can be characterized operationally by entanglement certification under different assumptions on the measurement devices~\cite{Wiseman2007,Saunders2010Experimental} and unified within generalized noncontextuality~\cite{zhang2026certification,zhang2026reacessing}. Entanglement and Bell nonlocality remain strictly inequivalent even under arbitrary generalized measurements~\cite{Barrett2002, Quintino2015}, while entangled states that are local in a single-copy Bell test can still reveal nonlocality under sequential filtering~\cite{Popescu1995,Hirsch2013} or multicopy activation~\cite{Navascues2011,Palazuelos2012}.

Within the standard Bell scenario, every entangled pure bipartite state violates a Bell inequality already with projection-valued measures (PVMs)~\cite{Gisin1991,GisinPeres1992}, whereas mixed entangled states need not. The canonical example is the two-qubit Werner family~\cite{Werner1989},
\begin{equation}
 \rho_W(v)=v\ket{\Psi^-}\bra{\Psi^-}
 +(1-v)\frac{\mbb{1}\otimes\mbb{1}}4,
 \label{eq:Werner}
\end{equation}
where $\ket{\Psi^-}=(\ket{01}-\ket{10})/\sqrt2$ and $v\in[0,1]$ denotes the visibility. Although $\rho_W(v)$ is entangled for $v>1/3$~\cite{Peres1996}, Werner~\cite{Werner1989} constructed an LHV model for all PVMs at $v=1/2$. Ac\'in, Gisin, and Toner~\cite{Acin2006} later showed that the exact PVM threshold is $1/K_G(3)$, where $K_G(3)$ is the Grothendieck constant of order three. Tighter bounds on this threshold have since been established~\cite{Hirsch2017,Designolle2023,Designolle2026}, and numerical optimization of LHV models by von Selzam and Marquardt~\cite{vonSelzam2025} gives the estimate $1/K_G(3)\simeq 0.691$. For general measurements, described by positive operator-valued measures (POVMs), Barrett established locality up to $v= 5/12$~\cite{Barrett2002}, separating entanglement from nonlocality under general measurements. This was later extended to other noisy entangled states~\cite{Almeida2007} and, by simulating POVMs with PVMs, improved to $ v\simeq0.458$~\cite {Hirsch2017,Designolle2023}. A local hidden-state model for all POVMs then gave locality up to the exact POVM steering threshold $v=1/2$~\cite{Zhang2024,Renner2024}. Beyond Werner states, algorithmic constructions~\cite{Hirsch2016,Cavalcanti2016,Fillettaz2018} and analytical two-qubit unsteerability criteria~\cite{Bowles2016,Zhang2026IBC,ZhangKwekChen2026Waves} have established locality for broader classes of entangled states.

\begin{figure}[t]
    \centering
    \includegraphics[width=\columnwidth]{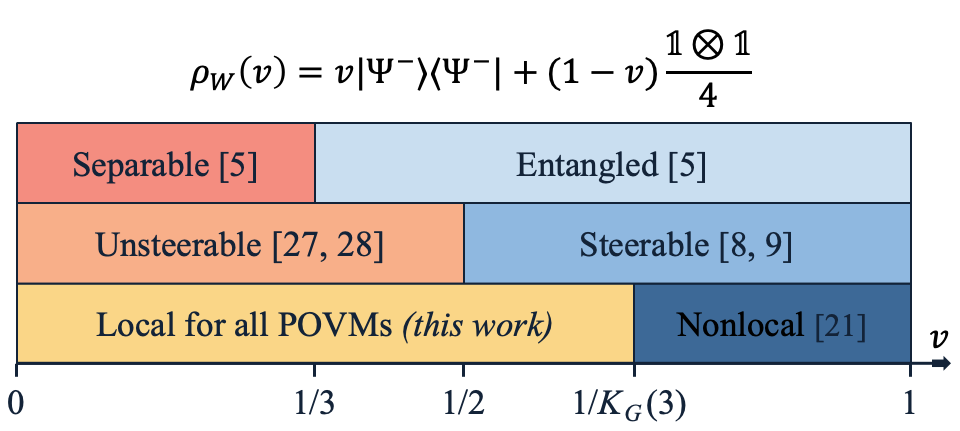}
    \caption{Exact thresholds for entanglement, steering, and nonlocality of two-qubit Werner states under arbitrary POVMs.}
    \label{fig:werner-boundaries}
\end{figure}

POVMs can yield stronger two-qubit Bell violations~\cite{Vertesi2010} and certify more randomness from a maximally entangled state~\cite{Acin2016} than PVMs. It has remained open, however, whether they can reveal nonlocality in states that are local for all PVMs. We answer this question for two-qubit Werner states. Let $\mc P$ and $\mc Q$ denote the sets of qubit PVMs and of finite-outcome qubit POVMs, respectively, and let \classes{X}{Y} denote the scenario in which Alice chooses a measurement from $\mc X$, and Bob from $\mc Y$. We prove that $\rho_W(v)$ is local in each of the scenarios \classes{P}{P}, \classes{Q}{P}, and \classes{Q}{Q} precisely when
\begin{equation}
 v\le 1/K_G(3).
 \label{eq:mainresult}
\end{equation}
Together with the known entanglement and steering thresholds, our result completes the characterization of the hierarchy of quantum correlations for two-qubit Werner states under arbitrary POVMs, as illustrated in Fig.~\ref{fig:werner-boundaries}.

\textit{Proof strategy.}---We prove Eq.~\eqref{eq:mainresult} in five steps.

\smallskip\noindent (i) Starting from any \classes{P}{P} LHV model,  we symmetrize it to $\mc L_v$ and construct a \classes{Q}{P} LHV model at the same visibility $v$ (Theorem~\ref{thm:one-side-lifting}).

\smallskip\noindent (ii) We extend Alice's response to obtain a $\mc B\text{--}\mc P$ LHV model with $\mc Q\subsetneq\mc B$, simulating all POVMs in $\mc Q$ and also certain nonphysical pseudo-POVMs (Definition~\ref{def:sim} and Corollary~\ref{cor:lift}), where $\mc B$ is defined independently of $\mc L_v$ 

\smallskip\noindent (iii) We show that $\mc Q\subseteq\mc K$ gives a \classes{Q}{Q} LHV model at visibility $v$ (Lemma~\ref{lem:two-sided}), where $\mc K:=\bigl\{\tfrac{2\msf B+\msf P}{3} \big| \msf B\in\mc B, \msf P,\tfrac{\msf B+\msf P}{2}\in\Psim\bigr\}$ and $\Psim$ is the set of projective-simulable POVMs~\cite{Hirsch2017,Oszmaniec2017}.

\smallskip\noindent (iv) By convex duality, we reduce this inclusion (Theorem~\ref{thm:universal}) to four linear inequalities for each active witness specified by four unit vectors (Lemma~\ref{lem:dual}).

\smallskip\noindent (v) We verify these inequalities analytically when the four vectors are nearly collinear (Lemma~\ref{lem:caps}), and elsewhere with finitely many elements of $\mc K$, checked by computer in exact rational arithmetic (Lemma~\ref{lem:finite}). In both cases, these elements are chosen independently of $\mc L_v$.

\smallskip\textit{Preliminaries.}---For POVMs $\msf N=(N_a)_a$ and $\msf M=(M_b)_b$ {with $\sum_a N_a=\sum_b M_b=\mbb1$ and $N_a, M_b\geq 0$}, the joint probabilities on $\rho_W(v)$ are given by the Born rule,
\begin{equation}
 p_v(a,b|\msf N,\msf M)=\tr[(N_a\otimes M_b)\rho_W(v)].
 \label{eq:born}
\end{equation}
An \classes{X}{Y} LHV model reproduces Eq.~\eqref{eq:born} for all $\msf N\in\mc X$ and $\msf M\in\mc Y$ via
\begin{equation}
 p_v(a,b|\msf N,\msf M)=\int_\Lambda d\nu(\lambda) p_A(a|\msf N,\lambda)p_B(b|\msf M,\lambda),
 \label{eq:target}
\end{equation}
with a setting-independent probability measure $\nu$ on $\Lambda$ and nonnegative, normalized local response functions $p_A(a|\msf N,\lambda)$, $p_B(b|\msf M,\lambda)$, measurable in $\lambda$.

A nontrivial qubit PVM along $\hat x\in S^2$ has projectors
\begin{equation}
 P_{s|\hat x}=\tfrac12(\mbb1+s\hat x\cdot\vec\sigma),\qquad s=\pm1,
 \label{eq:projector}
\end{equation}
where $\vec\sigma=( \sigma_x,\sigma_y, \sigma_z)$ is the Pauli vector (trivial PVMs $\{0,\mbb1\}$ use deterministic local responses). A \classes{P}{P} LHV model reproduces the PVM probabilities through
\begin{align}
 p_v(s,t|\hat x,\hat y)
 &=\tfrac14(1-stv \hat x\cdot\hat y)\notag\\
 &=\int_\Lambda d\nu(\lambda) p_A(s|\hat x,\lambda)p_B(t|\hat y,\lambda),
 \label{eq:inputmodel}
\end{align}
for all $\hat x,\hat y\in S^2$ and $s,t=\pm1$.

Every finite-outcome qubit POVM is a coarse-graining of a convex mixture of rank-one POVMs, each with at most four nonzero effects~\cite{Haapasalo2012}. Since LHV models extend to mixtures and coarse-grainings, it suffices to consider POVMs $\msf N=(N_a)_{a=1}^4$ of the form
\begin{equation}
 N_a=\mu_a(\mbb1+\hat x_a\cdot\vec\sigma),\quad
 \sum_a\mu_a=1,\quad \sum_a\mu_a\hat x_a=\vec0,
 \label{eq:povm}
\end{equation}
where $\mu_a\ge0$ and $\|\hat x_a\|=1$. Zero weights allow for fewer than four outcomes. If Bob measures a rank-one POVM with $M_b=\mu'_b(\mbb1+\hat y_b\cdot\vec\sigma)$, Eq.~\eqref{eq:born} becomes
\begin{equation}
 p_v(a,b|\msf N,\msf M)=\mu_a\mu'_b(1-v \hat x_a\cdot\hat y_b).
 \label{eq:target-pair}
\end{equation}

\textit{Step 1. One-sided lifting.}---We first allow Alice to perform an arbitrary POVM while Bob performs a PVM.
\begin{theorem}\label{thm:one-side-lifting}
Every \classes{P}{P} LHV model for $\rho_W(v)$ can be converted into a \classes{Q}{P} LHV model (and, by symmetry, a \classes{P}{Q} LHV model) at the same visibility $v$.
\end{theorem}
\begin{proof}
Fix a rank-one POVM $\msf N$ as in Eq.~\eqref{eq:povm}. Given any \classes{P}{P} LHV model for $\rho_W(v)$, we construct an explicit LHV model reproducing
\begin{equation}
 p_v(a,t|\msf N,\hat y)=\tfrac{\mu_a}{2}(1-tv \hat x_a\cdot\hat y)
 \label{eq:lift-target}
\end{equation}
for every direction $\hat y\in S^2$ of Bob's PVM and $t=\pm1$.

\emph{Symmetrizing the LHV model.}---Starting from Eq.~\eqref{eq:inputmodel}, we append a shared Haar-random orthogonal transformation $O\in O(3)$ to $\lambda$ (see Appendix~\ref{app:measurable} for a full treatment). Setting $\omega=(\lambda,O)$, distributed according to $d\widetilde\nu(\omega)=d\nu(\lambda)dO$ with the Haar measure $dO$, we define
\begin{align}
 \widetilde p_A(s|\hat x,\omega)
 &=\tfrac12\bigl[p_A(s|O\hat x,\lambda)+p_A(-s|{-O\hat x},\lambda)\bigr],\notag\\
 \widetilde p_B(t|\hat y,\omega)
 &=\tfrac12\bigl[p_B(t|O\hat y,\lambda)+p_B(-t|{-O\hat y},\lambda)\bigr].
 \label{eq:main-symmetrized-responses}
\end{align}
Equation~\eqref{eq:inputmodel} is preserved because $O\in O(3)$ preserves inner products and $(-s)(-O\hat x)=s O\hat x$. The resulting model $\mc L_v$ has two \emph{symmetries}: (S1) $\widetilde p_A(s|{-\hat x},\omega)=\widetilde p_A(-s|\hat x,\omega)$, and likewise for Bob. (S2) By Haar invariance, applying a common $R\in O(3)$ to all of Alice's and Bob's measurement directions leaves the joint distribution of all their outcomes unchanged.

In the following, Bob keeps $\widetilde p_B(t|\hat y,\omega)$ unchanged while Alice constructs her POVM response using an encoding map defined by $\widetilde p_A(s|\hat x,\omega)$ and a decoding map.

\emph{Encoding.}---From $\msf N$, Alice chooses an orthonormal \emph{encoding frame} $(\hat e_1,\hat e_2,\hat e_3)$ as specified below. Given $\omega$, she samples $s_k=\pm1$ according to $\widetilde p_A(s_k|\hat e_k,\omega)$, so that her sign string $\bm s=(s_1,s_2,s_3)$ has the conditional distribution
\begin{equation}
 p_A(\bm s|\omega)=\prod_{k=1}^3\widetilde p_A(s_k|\hat e_k,\omega).
 \label{eq:law}
\end{equation}

\emph{Decoding.}---Given $\bm s$, Alice outputs $a$ according to a decoding map $q(a|\bm s)$, so that her local POVM response is given by
\begin{equation}
 \widetilde p_A(a|\msf N,\omega)=\sum_{\bm s}q(a|\bm s)p_A(\bm s|\omega).
 \label{eq:main-lifted-response}
\end{equation}
Generalizing the decoding approach of Ref.~\cite{Renner2024}, we show that this response reproduces the target probabilities in Eq.~\eqref{eq:lift-target} whenever $q(a|\bm s)$ satisfies
\begin{subequations}
\begin{align}
 \frac18\sum_{\bm s}q(a|\bm s)&=\mu_a,
 \label{eq:decoder-even}\\
 \frac{q(a|\bm s)-q(a|{-\bm s})}{2}
 &=\mu_a\sum_{k=1}^3 s_k \hat x_a\cdot\hat e_k.
 \label{eq:decoder-odd}
\end{align}
\label{eq:decoder}
\end{subequations}

\emph{Reproducing the target probabilities.}---For fixed $\msf N$ and $\hat y$, the joint distribution of $\bm s$ and Bob's outcome $t$ is
\begin{equation}
 p(\bm s,t)=\int d\widetilde\nu(\omega) p_A(\bm s|\omega) \widetilde p_B(t|\hat y,\omega).
 \label{eq:encoded-joint}
\end{equation}
By Eq.~\eqref{eq:main-lifted-response}, the model outputs $a$ and $t$ with probability $\sum_{\bm s}q(a|\bm s)p(\bm s,t)$.

Write $p(\bm s)=\sum_{t=\pm1} p(\bm s,t)$. By (S1) and (S2) with the reflection $R=\mbb1-2\hat e_k\hat e_k^{T}$, reversing $s_k$ leaves $p(\bm s)$ unchanged, whereas (S1) and (S2) with $R=-\mbb1$ show that reversing $\bm s$ and $t$ leaves $p(\bm s,t)$ unchanged. Hence,
\begin{equation}
 p(\bm s)=\tfrac18,\qquad p(\bm s,t)=p(-\bm s,-t).
 \label{eq:sign-symmetry}
\end{equation}
We evaluate the even and odd parts of $q(a|\bm s)$ separately. By Eqs.~\eqref{eq:sign-symmetry} and~\eqref{eq:decoder-even}, the even part $\frac12[q(a|\bm s)+q(a|{-\bm s})]$ contributes $\frac12\sum_{\bm s}q(a|\bm s)[p(\bm s,t)+p(\bm s,-t)]=\frac12\sum_{\bm s}q(a|\bm s)p(\bm s)=\frac{\mu_a}2$. For the odd part, summing out the other two signs in Eq.~\eqref{eq:encoded-joint} and using Eq.~\eqref{eq:inputmodel} gives
\begin{equation}
 \sum_{\bm s}s_k p(\bm s,t)=-\frac{tv}{2} \hat e_k\cdot\hat y.
 \label{eq:single-sign}
\end{equation}
Since $\sum_k(\hat x_a\cdot\hat e_k)(\hat e_k\cdot\hat y)=\hat x_a\cdot\hat y$ for an orthonormal frame, we obtain
\begin{align}
 \sum_{\bm s}q(a|\bm s)p(\bm s,t)
 &=\frac{\mu_a}{2}+\mu_a\sum_{k=1}^3\hat x_a\cdot\hat e_k\sum_{\bm s}s_k p(\bm s,t)\notag\\
 &=\frac{\mu_a}{2}(1-tv \hat x_a\cdot\hat y).
 \label{eq:main-joint}
\end{align}

\emph{Choosing the decoding map.}---It remains to find a decoding map satisfying Eq.~\eqref{eq:decoder}. Choose the encoding frame $(\hat e_1,\hat e_2,\hat e_3)$ to be any orthonormal eigenbasis of $G=\sum_a\mu_a\hat x_a\hat x_a^T$ and set
\begin{equation}
 q(a|\bm s)=\frac{\mu_a}{2}\Bigl(1+\sum_{k=1}^3 s_k \hat x_a\cdot\hat e_k\Bigr)^2.
 \label{eq:main-decoding}
\end{equation}
Clearly $q(a|\bm s)\ge0$, and Eq.~\eqref{eq:decoder-odd} holds by construction, while Eq.~\eqref{eq:decoder-even} follows from $\tfrac18\sum_{\bm s}s_k s_l=\delta_{kl}$ and $\|\hat x_a\|=1$. To verify normalization, note that $G$ is diagonal in the encoding frame and $s_k^2=1$, so that
\begin{equation}
 \sum_a\mu_a\Bigl(\sum_{k=1}^3 s_k \hat x_a\cdot\hat e_k\Bigr)^2
 =\sum_{k,l}s_ks_l \hat e_k^TG\hat e_l=\tr G=1.
 \label{eq:frame-quadratic}
\end{equation}
Together with $\sum_a\mu_a=1$ and $\sum_a\mu_a\hat x_a=\vec0$, this gives $\sum_a q(a|\bm s)=1$ for every $\bm s$.

Exchanging Alice and Bob yields a \classes{P}{Q} LHV model.
\end{proof}

Combined with projective simulation of Bob's POVMs, which costs a factor $\sqrt{2/3}$ in visibility~\cite{Hirsch2017}, Theorem~\ref{thm:one-side-lifting} already gives \classes{Q}{Q} locality for $v\le\sqrt{2/3}/K_G(3)$, beyond the previous bound $v=1/2$~\cite{Zhang2024,Renner2024}. Since $K_G(3)\le1.4546$~\cite{Designolle2023}, this includes all $v\le0.561$.

\begin{remark}
The proof of Theorem~\ref{thm:one-side-lifting} generalizes projective simulation of POVMs~\cite{Hirsch2017,Oszmaniec2017}, which is the special case of one encoding direction per round: Alice measures a randomly chosen PVM and postprocesses its outcome. Here she uses her responses to three directions in the same round, and the decoding map in Eq.~\eqref{eq:main-decoding} is quadratic in the signs $s_k$. In the following, we allow arbitrary encoding directions and arbitrary quadratic decoding maps.
\end{remark}

\textit{Step 2. Extending the LHV model beyond physical POVMs.}---In Step~1 we chose an orthonormal encoding frame $(\hat e_1, \hat e_2, \hat e_3)$ and a decoding map $q(a|\bm s)$ giving a \classes{Q}{P} LHV model for a given POVM on Alice's side against arbitrary PVMs on Bob's side. We now reverse the question: given an arbitrary encoding frame and a quadratic decoding map, which operators on Alice's side do they simulate against arbitrary PVMs on Bob's side? Table~\ref{tab:encoding-decoding} compares the two constructions.

\begin{table*}[t]
\caption{Alice's encoding and decoding maps in Steps~1 and~2. The encoding map depends on $\mc L_v$ through $\widetilde p_A(s|\hat x,\omega)$; in the \classes{B}{P} model, the decoding map may also depend on $\mc L_v$ (Appendix~\ref{app:dependence}).} 
\label{tab:encoding-decoding}
\centering
\small
\renewcommand{\arraystretch}{1.22}
\begin{tabular*}{\textwidth}{@{\extracolsep{\fill}}lll@{}}
\toprule
 & \classes{Q}{P} LHV model (Theorem~\ref{thm:one-side-lifting})
 & \classes{B}{P} LHV model (Corollary~\ref{cor:lift})\\
\midrule
Encoding frame & An orthonormal eigenbasis $(\hat e_k)_{k=1}^3$ 
 & Any $n\le3$ unit directions $(\hat d_k)_{k=1}^n$\\
Encoding map & $p_A(\bm s|\omega)=\prod_{k=1}^3\widetilde p_A(s_k|\hat e_k,\omega)$
 & $p_A(\bm s|\omega)=\prod_{k=1}^n\widetilde p_A(s_k|\hat d_k,\omega)$\\
Decoding map & $q(a|\bm s)=\tfrac{\mu_a}{2}\bigl(1+\sum_k s_k \hat x_a\cdot\hat e_k\bigr)^2$
 & Any quadratic $q(a|\bm s)$, e.g., Eq.~\eqref{eq:elementary-decoder}\\
\bottomrule
\end{tabular*}
\end{table*}

\begin{definition}\label{def:pseudo}
A qubit pseudo-POVM is a finite list $\msf B=(B_a)_a$ of Hermitian operators
\begin{equation}
 B_a:=\mu_a\mbb1+\vec z_a\cdot\vec\sigma,\quad
 \mu_a\ge0,\quad \sum_a B_a=\mbb1 .
 \label{eq:pseudo}
\end{equation}
It is a POVM if and only if $\|\vec z_a\|\le\mu_a$ for every $a$.
\end{definition}

\emph{Generalized encoding and decoding.}---Bob retains the symmetrized response $\widetilde p_B(t|\hat y,\omega)$. Alice chooses an arbitrary encoding frame of $n\leq3$ unit directions $\hat d_k$, which need not be orthogonal. Given $\omega$, she samples each $s_k=\pm1$ according to $\widetilde p_A(s_k|\hat d_k,\omega)$ and outputs $a$ according to a decoding map $q(a|\bm s)\ge0$ that is quadratic in the signs. Writing $\msf B$ for the pseudo-POVM simulated in this way (Proposition~\ref{prop:pseudo-simulation}), Alice's local response is
\begin{equation}
 \widetilde p_A(a|\msf B,\omega)=\sum_{\bm s}q(a|\bm s)p_A(\bm s|\omega),
 \label{eq:general-response}
\end{equation}
where the encoding map is that of Eq.~\eqref{eq:law} for the new frame, $p_A(\bm s|\omega)=\prod_{k=1}^n\widetilde p_A(s_k|\hat d_k,\omega)$. A general quadratic decoding map has the form
\begin{equation}
 q(a|\bm s)=
 \underbrace{c_{a0}+\sum_{1\le k<l\le n}c_{akl}s_ks_l}_{\text{even part}}
 +\underbrace{\sum_{k=1}^n c_{ak}s_k}_{\text{odd part}},
 \label{eq:quad-decoder}
\end{equation}
where $\sum_a c_{a0}=1$ and $\sum_a c_{ak}=\sum_a c_{akl}=0$ because $\sum_a q(a|\bm s)=1$ for all $\bm s\in\{\pm1\}^n$.

\begin{proposition}\label{prop:pseudo-simulation}
For any encoding frame $(\hat d_k)_{k=1}^n$ with $n\le3$ and any quadratic decoding map~\eqref{eq:quad-decoder}, the responses $\widetilde p_A(a|\msf B,\omega)$ and $\widetilde p_B(t|\hat y,\omega)$ simulate the pseudo-POVM $\msf B$ with elements $B_a=\mu_a\mbb1+\vec z_a\cdot\vec\sigma$ against every PVM on Bob's side at visibility $v$, where
\begin{equation}
 \mu_a=\sum_{\bm s}p(\bm s)q(a|\bm s),\qquad
 \vec z_a=\sum_{k=1}^n c_{ak}\hat d_k,
 \label{eq:readout}
\end{equation}
and $p(\bm s):=\int d\widetilde\nu(\omega)\,p_A(\bm s|\omega)$ is Alice's marginal sign distribution.
\end{proposition}

\begin{proof}
By Eq.~\eqref{eq:general-response}, the joint distribution of Alice's and Bob's outcomes is $\sum_{\bm s}q(a|\bm s)p(\bm s,t)$, where $p(\bm s,t)=\int d\widetilde\nu(\omega)\,p_A(\bm s|\omega)\widetilde p_B(t|\hat y,\omega)$. 

The second relation of Eq.~\eqref{eq:sign-symmetry}, i.e,  $p(-\bm s,t)=p(\bm s,-t)$ holds for any frame. The even part of $q(a|\bm s)$ is $\frac12[q(a|\bm s)+q(a|{-\bm s})]$, so it contributes
\begin{align*}
 &\sum_{\bm s}\tfrac12\bigl[q(a|\bm s)+q(a|{-\bm s})\bigr]p(\bm s,t)\\
 &\quad=\tfrac12\sum_{\bm s}q(a|\bm s)\bigl[p(\bm s,t)+p(\bm s,-t)\bigr]=\frac{\mu_a}2.
\end{align*}
For the odd part, summing $p(\bm s,t)$ over all signs except $s_k$ gives $\sum_{s_l:\,l\neq k}p(\bm s,t)
 =\int d\widetilde\nu(\omega)\widetilde p_A(s_k|\hat d_k,\omega)\widetilde p_B(t|\hat y,\omega)$, which is $\tfrac14(1-s_ktv\,\hat d_k\cdot\hat y)$ by Eq.~\eqref{eq:inputmodel}, so $\sum_{\bm s}s_kp(\bm s,t)=-\frac{tv}2\hat d_k\cdot\hat y$. Combining the two contributions gives
\begin{align}
 \sum_{\bm s}q(a|\bm s)p(\bm s,t)
 &=\frac{\mu_a}{2}-\frac{tv}{2}\sum_k c_{ak}\hat d_k\cdot\hat y\notag\\
 &=\tr[(B_a\otimes P_{t|\hat y})\rho_W(v)].
 \label{eq:pseudo-joint}
\end{align}
Finally, $\mu_a\geq0$, and $\sum_aq(a|\bm s)=1$ implies $\sum_a\mu_a=1$ and $\sum_ac_{ak}=0$ for every $k$, so $\sum_aB_a=\mbb1$.
\end{proof}

\yujie
It is worth noting that in Eq.~\eqref{eq:readout}, the Bloch vectors $\vec z_a$ do not depend on the model $\mc L_v$, whereas the weights $\mu_a$ generally depend on $\mc L_v$ through $p(\bm s)$. For an orthonormal frame, however, $p(\bm s)=\frac{1}{8}$ in every model by Eq.~\eqref{eq:sign-symmetry}, so $\mu_a$ is also independent of $\mc L_v$; this applies both to Theorem~\ref{thm:one-side-lifting} and the pseudo-POVM in the example below.

\begin{example}
Take an orthonormal frame $(\hat e_1,\hat e_2,\hat e_3)$ and define the quadratic decoding map by
\begin{equation}
 \begin{aligned}
 q(1|\bm s),q(2|\bm s)&=\tfrac14(1+s_1)(1\pm s_2),\\
 q(3|\bm s),q(4|\bm s)&=\tfrac14(1-s_1)(1\pm s_3).
 \end{aligned}
 \label{eq:elementary-decoder}
\end{equation}
Since $p(\bm s)=1/8$ for an orthonormal frame, Eq.~\eqref{eq:readout} gives
\begin{equation}
 \begin{aligned}
 B_{1,2}&=\tfrac14[\mbb1+(\hat e_1\pm\hat e_2)\cdot\vec\sigma],\\
 B_{3,4}&=\tfrac14[\mbb1-(\hat e_1\mp\hat e_3)\cdot\vec\sigma],
 \end{aligned}
 \label{eq:nonphysical}
\end{equation}
none of which is positive semidefinite.
\end{example}

\yujie 

\begin{definition}\label{def:sim}
For a symmetric \classes{P}{P} LHV model $\mc L_v$, let $\mc B(\mc L_v)$ be the set of pseudo-POVMs that Alice can simulate in $\mc L_v$ by mixing encoding frames and decoding maps as in Proposition~\ref{prop:pseudo-simulation}. We define
\begin{equation}
 \mc B:=\bigcap_{\mc L_v}\mc B(\mc L_v),
 \label{eq:universal-B}
\end{equation}
where $\mc L_v$ runs over all symmetric \classes{P}{P} LHV models.
\end{definition}

\yujie 
For non-orthogonal frames, we show in Appendix~\ref{app:dependence} that $p(\bm s)$ obeys bounds valid in every symmetric model. This lets Alice adapt her decoding map so that the simulated weights remain fixed, which we use to construct $\msf B\in \mc B(\mc L_v)$ for every $\mc L_v$.
\blk

Theorem~\ref{thm:one-side-lifting}, Proposition~\ref{prop:pseudo-simulation}, and the above example immediately imply the following.

\begin{corollary}\label{cor:lift}
We have $\mc Q\subsetneq\mc B$, and every \classes{P}{P} LHV model for $\rho_W(v)$ can be converted into a \classes{B}{P} LHV model (and, by symmetry, a \classes{P}{B} LHV model) at the same visibility $v$
\end{corollary}

\textit{Step 3. A three-branch LHV model.}--- \yujie We now show how the \classes{B}{P} LHV model of Corollary~\ref{cor:lift} can yield a \classes{Q}{Q} LHV model. Specifically, we seek a decomposition of each POVM $\msf N$ into a pseudo-POVM $\msf B$ and a projective-simulable POVM $\msf P$, so that a \classes{Q}{Q} LHV model can be obtained as a convex combination of a \classes{B}{P}, a \classes{P}{B}, and a \classes{P}{P} LHV model. \blk 

Let $\Psim$ denote the set of projective-simulable POVMs, i.e., POVMs obtained by measuring a randomly chosen PVM and classically postprocessing its outcomes~\cite{Hirsch2017,Oszmaniec2017}.

\begin{lemma}\label{lem:two-sided}
Define
\begin{equation}
 \mc K:=\bigl\{\tfrac{2\msf B+\msf P}{3} \big| \msf B\in\mc B,\ \msf P,\tfrac{\msf B+\msf P}{2}\in\Psim\bigr\}.
 \label{eq:twothirds}
\end{equation}
If $\mc Q\subseteq\mc K$, then every \classes{P}{P} LHV model for $\rho_W(v)$ can be converted into a \classes{Q}{Q} LHV model at visibility $v$.
\end{lemma}
\begin{proof}
For each POVM $\msf N$, fix a decomposition $\msf N=\tfrac13(2\msf B_{\msf N}+\msf P_{\msf N})$ as in Eq.~\eqref{eq:twothirds} and write $\msf P'_{\msf N}:=\tfrac12(\msf B_{\msf N}+\msf P_{\msf N})\in\Psim$, and similarly for $\msf M$. By bilinearity of the Born rule, for any two POVMs $\msf N$ and $\msf M$, we have
\begin{align}
 p_v(a,b|\msf N,\msf M)
 &=\tfrac49 p_v(a,b|\msf B_{\msf N},\msf P'_{\msf M})+\tfrac49 p_v(a,b|\msf P'_{\msf N},\msf B_{\msf M})\notag\\
 &\quad+\tfrac19 p_v(a,b|\msf P_{\msf N},\msf P_{\msf M}).
 \label{eq:three-branch}
\end{align}
The first term admits an LHV model by Corollary~\ref{cor:lift} since Bob can realize $\msf P'_{\msf M}\in\Psim$ by a randomly chosen PVM and classical postprocessing. The second term admits one LHV model in the same way, with Alice and Bob's roles exchanged. The third term is a \classes{P}{P} LHV model followed by postprocessing. A shared random variable selects the branch with probabilities $(\tfrac49,\tfrac49,\tfrac19)$, which gives the desired \classes{Q}{Q} LHV model.
\end{proof}
\begin{remark}
The weight $\tfrac23$ in Eq.~\eqref{eq:twothirds} is chosen for convenience: any decomposition $\msf N=\tau\msf B+(1-\tau)\msf P$ with $\msf B\in\mc B$ and $\msf P, [\tau\msf B+2(1-\tau)\msf P]/(2-\tau)\in\Psim$ gives three branches with probabilities $\tfrac12\tau(2-\tau)$, $\tfrac12\tau(2-\tau)$, and $(1-\tau)^2$. We take $\tau=\tfrac23$, for which we establish Theorem~\ref{thm:universal} below.
\end{remark}

The remaining task is to establish the following geometric inclusion, which we prove in Steps~4 and~5.

\begin{theorem}\label{thm:universal}
Every qubit POVM lies in the set $\mc K$ of Eq.~\eqref{eq:twothirds},
\begin{equation}
 \mc Q\subseteq\mc K.
 \label{eq:universal}
\end{equation}
\end{theorem}

\begin{remark}
The extension beyond physical POVMs in Step~2 is essential to this construction. Indeed, if we replaced $\mc B$ by $\mc Q$ in Eq.~\eqref{eq:twothirds}, any extremal POVM admitting the decomposition in Eq.~\eqref{eq:twothirds} would necessarily satisfy $\msf N=\msf B=\msf P\in\Psim$. This excludes, for example, the regular tetrahedral POVM, which is extremal but not projective-simulable. Hence the inclusion in Eq.~\eqref{eq:universal} would fail.
\end{remark}

\textit{Step 4. Dual characterization.}---Following Ref.~\cite{Zhang2026IBC}, we consider arbitrary Hermitian witnesses $\msf X=(X_a)_{a=1}^4$. Since $\mc K$ is convex and compact (Appendix~\ref{app:dual}), the separating hyperplane theorem shows that $\mc Q\subseteq\mc K$ holds if and only if
\begin{equation}
 \max_{\msf N\in\mc Q}\sum_a\tr(X_aN_a)
 \leq\max_{\msf K\in\mc K}\sum_a\tr(X_aK_a)
 \label{eq:dual-witness}
\end{equation}
for every witness $\msf X=(X_a)_{a=1}^4$. By complementary slackness (Appendix~\ref{app:dual}), it suffices to consider $X_a=\alpha_a(\hat p_a\cdot\vec\sigma-\mbb1)$ where $\alpha_a\geq0$ and the unit vectors $\hat p_a$ satisfy $\sum_aw_a\hat p_a=\vec0$ for some $w_a\geq0$ with $\sum_aw_a=1$. We call such a tuple $(\hat p_a)_{a=1}^4$ an \emph{active witness}. The left-hand side of Eq.~\eqref{eq:dual-witness} is then zero, attained by $N_a=w_a(\mbb1+\hat p_a\cdot\vec\sigma)$. Writing $K_a=\mu_a\mbb1+\vec z_a\cdot\vec\sigma$, Eq.~\eqref{eq:dual-witness} reduces to
\begin{equation}
 \max_{\msf K\in\mc K}
 \sum_a\alpha_a(\hat p_a\cdot\vec z_a-\mu_a)\geq0.
 \label{eq:score-gap}
\end{equation}
Since $\alpha_a\geq0$ are arbitrary, we have the following criterion.

\begin{lemma}\label{lem:dual}
$\mc Q\subseteq\mc K$ if and only if for every active witness $(\hat p_a)_{a=1}^4$, there exists a pseudo-POVM $\msf K=(K_a=\mu_a\mbb1+\vec z_a\cdot\vec\sigma)_{a=1}^4\in\mc K$ satisfying
\begin{equation}
 \hat p_a\cdot\vec z_a\geq\mu_a,\qquad a=1,\ldots,4.
 \label{eq:contact}
\end{equation}
\end{lemma}

We say that $\msf K$ \emph{covers} an active witness if it satisfies Eq.~\eqref{eq:contact}. By symmetry under orthogonal transformations and outcome permutations, it suffices to consider a five-parameter family of active witnesses (Appendix~\ref{app:geom}).

\textit{Step 5. Analytic and computer-assisted coverage.}---Unlike a POVM, for which $\hat p_a\cdot\vec z_a\leq\|\vec z_a\|\leq\mu_a$, a pseudo-POVM can satisfy Eq.~\eqref{eq:contact} strictly and thus cover a whole neighborhood of active witnesses. Away from nearly collinear configurations, we verify by computer that finitely many pseudo-POVMs suffice. When all four directions instead lie near a single axis, we construct the decomposition~\eqref{eq:twothirds} analytically. Since $\mc K$ does not depend on $\mc L_v$, neither the analytic nor the computer-assisted proof (Appendices~\ref{app:caps} and~\ref{app:finite}) requires $\mc L_v$ to be known explicitly.

\begin{lemma}\label{lem:caps}
Let $(\hat p_a)_{a=1}^4$ be an active witness with weights $w_a\ge 0$ satisfying $\sum_aw_a=1$ and $\sum_aw_a\hat p_a=\vec0$. If some unit vector $\hat g$ satisfies
\begin{equation}
 |\hat g\cdot\hat p_a|\geq\sqrt{24/25},\qquad a=1,\ldots,4,
 \label{eq:caps}
\end{equation}
then the POVM $\msf N$ with $N_a=w_a(\mbb1+\hat p_a\cdot\vec\sigma)$ lies in $\mc K$. In particular, $(\hat p_a)_{a=1}^4$ is covered by the POVM it defines, with equality in Eq.~\eqref{eq:contact}.
\end{lemma}
Appendix~\ref{app:caps} proves $\msf N \in \mc K$ by  constructing $\msf B$, $\msf P$, and $\msf P'=(\msf B+\msf P)/2$ explicitly.
\begin{lemma}\label{lem:finite}
Up to orthogonal transformations and outcome permutations, $2{,}645$ pseudo-POVMs in $\mc K$ cover every active witness that admits no $\hat g$ satisfying Eq.~\eqref{eq:caps}.
\end{lemma}

Appendix~\ref{app:finite} partitions the five-parameter domain into $10{,}455$ boxes. Of these, $5{,}044$ contain no tetrahedron labeled as in Appendix~\ref{app:geom}, and $563$ satisfy the hypotheses of Lemma~\ref{lem:caps}. For each of the remaining $4{,}848$ boxes, we verify in exact rational arithmetic that one of the $2{,}645$ pseudo-POVMs, built from the seven frames of Appendix~\ref{app:frames}, covers the entire box~\cite{WernerCertificate2026}.

\begin{proof}[Proof of Theorem~\ref{thm:universal} and Eq.~\eqref{eq:mainresult}]
By Lemmas~\ref{lem:caps} and~\ref{lem:finite}, every active witness is covered by an element of $\mc K$, so Lemma~\ref{lem:dual} proves Theorem~\ref{thm:universal}.

For $v\leq 1/K_G(3)$, $\rho_W(v)$ admits a \classes{P}{P} LHV model~\cite{Acin2006}. Theorem~\ref{thm:one-side-lifting} gives \classes{Q}{P} locality, and Theorem~\ref{thm:universal} together with Lemma~\ref{lem:two-sided} gives \classes{Q}{Q} locality. Since PVMs already detect nonlocality for $v>1/K_G(3)$~\cite{Acin2006}, Eq.~\eqref{eq:mainresult} follows.
\end{proof}

\textit{Conclusion.}---Combined with the separability threshold $v_{\rm ent}=1/3$~\cite{Peres1996} and the POVM steering threshold $v_{\rm steer}=1/2$~\cite{Zhang2024,Renner2024}, our result that the projective threshold $v_{\rm Bell}=1/K_G(3)$~\cite{Acin2006} also holds for POVMs settles the entanglement, steering, and Bell nonlocality boundaries of two-qubit Werner states under arbitrary generalized measurements, up to the numerical value of $K_G(3)$. In particular, all steerable Werner states with $1/2<v\le 1/K_G(3)$ remain Bell-local under arbitrary POVMs, so these are the first entangled states for which the nontrivial Bell-locality threshold has been shown to remain unchanged under generalized measurements. LHV models for Werner states have been used to construct models for many other entangled states, both analytically~\cite{Almeida2007} and algorithmically~\cite{Hirsch2016,Fillettaz2018}. Since locality under arbitrary POVMs is preserved by local channels and by mixing with separable and POVM-unsteerable states, our result likewise extends to every state, in any local dimension, obtained in this way from $\rho_W(v)$ with $v\le1/K_G(3)$. For steering, POVMs and PVMs give the same threshold for Werner states in every dimension~\cite{zhangchen2026}. Whether the same holds for the Bell-locality threshold in higher dimensions remains an open question.

\textit{AI disclosure.}---In late August 2026, Y.Z. proved the one-sided lifting theorem (Theorem~\ref{thm:one-side-lifting}), building on an idea introduced in Ref.~\cite{Renner2024}. Combined with known projective-simulation bounds~\cite{Hirsch2017,Oszmaniec2017}, this immediately yielded an LHV model for two-qubit Werner states under arbitrary POVMs up to visibility $v=\sqrt{2/3}/K_{G}(3)\ge 0.561$. Y.Z. and Martin J. Renner discussed extensions of these results in several directions, including an improved analytical locality bound $v\simeq0.615$ obtained with assistance from ChatGPT~6 Astra. In early December 2026, A.Z., X.B., and Y.C. of the AI for Science team at OpenRSI contacted Y.Z. after independently obtaining numerical results for an improved POVM locality bound for two-qubit Werner states. Their approach combined analytical techniques from Y.Z.'s earlier work~\cite{Zhang2026IBC} with computer-assisted numerical methods developed using ChatGPT~6.2 Astra. Motivated by these findings, we studied the problem further in interaction with ChatGPT~6.2 Astra and ChatGPT~6.3 Astra. Combining techniques from both lines of work with new ideas developed afterward, we established an LHV model for two-qubit Werner states under arbitrary POVMs up to the exact projective threshold $v=1/K_G(3)$. AI played a substantial role in developing the proof, particularly the analytic geometric criterion (Lemma~\ref{lem:caps}) and the computer-assisted verification (Lemma~\ref{lem:finite}). Claude Opus~5.5 was also used to check the proofs and the code. All of these tools were used to refine the presentation of the manuscript. The authors take full responsibility for the contents of this paper.

\noindent\textit{Acknowledgments.}---Y.Z. thanks Martin J. Renner for many discussions on this project and related topics and for his contributions to its early stage. In recognition of these contributions, he was offered coauthorship, but preferred to be acknowledged here. Y.Z. is also particularly grateful to Eric Chitambar for many insightful discussions of this problem over the years. Y.Z. acknowledges support from the Institute for Quantum Computing at the University of Waterloo and Perimeter Institute for Theoretical Physics. Research at both institutes is supported in part by Innovation, Science and Economic Development Canada. Perimeter Institute also receives support from the Province of Ontario through the Ministry of Colleges and Universities.

\bibliography{ref}

\onecolumngrid
\clearpage
\raggedbottom
\linespread{1}\selectfont
\setlength{\abovedisplayskip}{5pt plus 1pt minus 1pt}
\setlength{\belowdisplayskip}{5pt plus 1pt minus 1pt}
\setlength{\abovedisplayshortskip}{2pt plus 1pt}
\setlength{\belowdisplayshortskip}{4pt plus 1pt minus 1pt}
\providecommand{\subt}[1]{}
\renewcommand{\subt}[1]{\par\smallskip\noindent\textit{#1.}---}
\begin{center}
{\large\bfseries Supplemental Material}\\[4pt]
{\bfseries Exact Locality Bound for Two-Qubit Werner States}
\end{center}
\appendix
\setcounter{secnumdepth}{2}
\setcounter{equation}{0}
\renewcommand{\theequation}{\thesection\arabic{equation}}
\renewcommand{\theHequation}{SM.\thesection.\arabic{equation}}

\section{Measurability assumption for a general LHV model}\label{app:measurable}

The symmetrization step in the proof of Theorem~1 requires that the response functions be measurable in the measurement direction and the hidden variable. \yujie Specifically, Eq.~\eqref{eq:inputmodel} only requires $\lambda\mapsto p_A(s|\hat x,\lambda)$ (and likewise $p_B$) to be measurable on $\Lambda$ for each fixed direction $\hat x\in S^2$, whereas the Haar average over $O\in O(3)$ in Eq.~\eqref{eq:main-symmetrized-responses} integrates over $O(3)\times\Lambda$ and therefore requires the map $(\hat x,\lambda)\mapsto p_A(s|\hat x,\lambda)$ to be measurable with respect to the product $\sigma$-algebra on $S^2\times\Lambda$. \blk\ In this section, we show how this assumption can be removed.

Starting from an arbitrary \classes{P}{P} LHV model at visibility $v$, we first construct a measurable model at visibility $\eta^2v$ for every $0<\eta<1$ and then take the limit $\eta\to1$.

Choose finitely many unit vectors $\hat w_j$ whose convex hull contains the ball of radius $\eta$~\cite{Hirsch2017,Designolle2023}. Triangulating this convex hull using its vertices gives continuous functions $c_j(\hat x)\ge0$ satisfying $\sum_jc_j(\hat x)=1$ and $\sum_jc_j(\hat x)\hat w_j=\eta\hat x$. For each party $D=A,B$, define
\begin{equation}
 p_D^\eta(s|\hat x,\lambda)=\sum_jc_j(\hat x)p_D(s|\hat w_j,\lambda).
 \label{eq:finite-interpolation}
\end{equation}
These responses are measurable since the sum is finite and each $p_D(s|\hat w_j,\lambda)$ is measurable in $\lambda$. By bilinearity, they reproduce Eq.~\eqref{eq:inputmodel} at visibility $\eta^2v$. Steps~1--5 therefore establish \classes{Q}{P} and \classes{Q}{Q} locality at $\eta^2v$.

For any finite collection of measurement settings, locality at $v$ follows by taking $\eta\to1$, since the local polytope is closed. To obtain a single LHV model for all settings, consider the space of deterministic strategies assigning an outcome to every measurement of each party. This space is a compact product of finite discrete sets. Each prescribed joint outcome probability defines a closed constraint on the weak-$*$ compact space of probability measures over deterministic strategies. Since every finite collection of constraints is satisfiable, the finite intersection property guarantees a single measure satisfying all of them.
\section{Proof of Lemma~\ref{lem:dual}}\label{app:dual}

By the reduction preceding Eq.~\eqref{eq:povm}, four outcomes suffice, so $\mc Q$, $\Psim$, $\mc B$, and $\mc K$ here denote their four-outcome elements. Necessity is immediate: if $\mc Q\subseteq\mc K$, the POVM $N_a=w_a(\mbb1+\hat p_a\cdot\vec\sigma)$ covers the active witness $(\hat p_a)_{a=1}^4$, with equality in Eq.~\eqref{eq:contact}. For sufficiency, assume every active witness is covered; by Step~4, we must show Eq.~\eqref{eq:dual-witness} for every Hermitian $\msf X=(X_a)_{a=1}^4$. By semidefinite programming duality,
\begin{equation}
 \max_{\msf N\in\mc Q}\sum_a\tr(X_aN_a)=\min\bigl\{\tr Z:\ Z\geq X_a,\ a=1,\ldots,4\bigr\},
 \label{eq:witness-sdp}
\end{equation}
with strong duality and dual attainment ensured by the strictly feasible POVM $N_a=\mbb1/4$. Let $Z$ be a minimizer and $\msf N$ a maximizer, so that $Z-X_a\geq0$ and $(Z-X_a)N_a=0$. It suffices to find $\msf K\in\mc K$ with $\sum_a\tr(X_aK_a)\geq\tr Z$.

If $X_a=Z$ for some $a$, the trivial measurement that always outputs $a$ lies in $\mc K$ and gives $\tr X_a=\tr Z$. Otherwise, $Z-X_a\neq0$ annihilates $N_a$, so every nonzero $N_a$ has rank one. Permuting labels so that $N_a\neq0$ exactly for $a\leq r$,
\begin{equation}
 N_a=w_a(\mbb1+\hat p_a\cdot\vec\sigma),\qquad
 X_a-Z=\alpha_a(\hat p_a\cdot\vec\sigma-\mbb1),\qquad
 w_a,\alpha_a>0,\qquad a\leq r.
 \label{eq:reduced-witness}
\end{equation}
With $w_a=0$ and $\hat p_a=\hat p_1$ for $a>r$, $\sum_aN_a=\mbb1$ makes $(\hat p_a)_{a=1}^4$ an active witness; let $\msf K\in\mc K$, with $K_a=\mu_a\mbb1+\vec z_a\cdot\vec\sigma$, cover it. Merging its outcomes $a>r$ into outcome $1$ gives $\msf K'\in\mc K$ with $K'_a=0$ for $a>r$ and, since $\hat p_a=\hat p_1$ for $a>r$, $\hat p_a\cdot\vec z '_a\geq\mu'_a$ for $a\leq r$, where $K'_a=\mu'_a\mbb1+\vec z '_a\cdot\vec\sigma$. As $\sum_{a\leq r}K'_a=\mbb1$,
\begin{equation}
 \sum_a\tr(X_aK'_a)-\tr Z=\sum_{a\leq r}\tr[(X_a-Z)K'_a]=2\sum_{a\leq r}\alpha_a(\hat p_a\cdot\vec z '_a-\mu'_a)\geq0.
\end{equation}

Finally, $\mc K$ is convex and closed under coarse-graining because $\mc B$ and $\Psim$ are. For compactness, the Haar average over $O\in O(3)$ makes the sign probabilities $p(\bm s)$ continuous in the encoding directions, by continuity of translations in $L^1(O(3))$ and boundedness of the response functions. Hence $\mc B(\mc L_v)$, the convex hull of a continuous image of a compact parameter set, is compact, and so is their intersection $\mc B=\bigcap_{\mc L_v}\mc B(\mc L_v)$.  Therefore $\mc K$ is also compact, since $\Psim$ is compact and the midpoint constraint in $ \mc K=\bigl\{\tfrac{2\msf B+\msf P}{3} \big| \msf B\in\mc B,\ \msf P,\tfrac{\msf B+\msf P}{2}\in\Psim\bigr\}$ is closed.\nobreak\hfill$\square$

\section{Proof of Lemma~\ref{lem:caps}}\label{app:caps}
\subsection{Dependence on $\mc L_v$}\label{app:dependence}

Throughout this appendix, $\mc L_v$ is an arbitrary symmetric \classes{P}{P} LHV model for $\rho_W(v)$, obtained as in Step~1. By Proposition~\ref{prop:pseudo-simulation}, the Bloch vectors $\vec z_a=\sum_kc_{ak}\hat d_k$ do not depend on $\mc L_v$. The weights $\mu_a=\sum_{\bm s}p(\bm s)q(a|\bm s)$ depend on $\mc L_v$, but, as we show next, only through the probability $D(\theta)$ that two signs $s,s'=\pm1$ disagree when, given $\omega$, they are sampled independently according to $\widetilde p_A(s|\hat x,\omega)$ and $\widetilde p_A(s'|\hat x',\omega)$ for directions $\hat x$ and $\hat x'$ at angle $\theta$:
\begin{equation}
 D(\theta)=\frac12\Bigl[1-\int d\widetilde\nu(\omega) A(\hat x,\omega)A(\hat x',\omega)\Bigr],\qquad A(\hat x,\omega)=\sum_{s=\pm1}s \widetilde p_A(s|\hat x,\omega).
 \label{eq:D}
\end{equation}
Moreover, by Haar invariance, the right-hand side of Eq.~\eqref{eq:D} depends only on the angle $\theta$ between $\hat x$ and $\hat x'$.

Specifically, to compute $\mu_a$, we average each term of Eq.~\eqref{eq:quad-decoder} over $p(\bm s)=\int d\widetilde\nu(\omega)\,p_A(\bm s|\omega)$. The constant term gives $c_{a0}$. Each linear term gives $c_{ak}\sum_{\bm s}p(\bm s)s_k=0$ as $p(\bm s)=p(-\bm s)$. Each quadratic term gives $c_{akl}\sum_{\bm s}p(\bm s)s_ks_l$. Since $p_A(\bm s|\omega)=\prod_m\widetilde p_A(s_m|\hat d_m,\omega)$, summing over the signs other than $s_k$ and $s_l$ gives
\begin{equation*}
 \sum_{\bm s}p(\bm s)s_ks_l=\int d\widetilde\nu(\omega)\,A(\hat d_k,\omega)A(\hat d_l,\omega)=1-2D(\theta_{kl}),
\end{equation*}
where $\theta_{kl}$ is the angle between $\hat d_k$ and $\hat d_l$, and the last step is Eq.~\eqref{eq:D}. Hence
\begin{equation}
 \mu_a=c_{a0}+\sum_{k<l}c_{akl}\bigl[1-2D(\theta_{kl})\bigr].
 \label{eq:weights-D}
\end{equation}

\emph{Orthonormal frames.}---By the first relation in Lemma~\ref{lem:D-bounds} below, $D(\pi/2)=\frac12$. In an orthonormal frame, $\theta_{kl}=\pi/2$, so Eq.~\eqref{eq:weights-D} gives $\mu_a=c_{a0}$ for every $\mc L_v$. Thus, the construction of Theorem~\ref{thm:one-side-lifting} works for every $\mc L_v$.

\emph{Non-orthogonal frames.}---For other frames, $\mu_a$ depends on $\mc L_v$ through $D(\theta)$. To construct a list $\msf B$ that can be simulated for every $\mc L_v$, we let the decoding map depend on $\mc L_v$, as described below.

\emph{Choosing $\msf B$ independently of $\mc L_v$.}---We proceed in four steps to ensure the choice of $\msf B$ is in all $\mc B(\mc L_v)$.

First, we fix a decoding map with outcomes $1,\ldots,4$ and an extra outcome $\varnothing$, with probabilities $\tilde q(a|\bm s)$ and $\tilde q(\varnothing|\bm s)$, so that $\sum_{a=1}^4\tilde q(a|\bm s)=1-\tilde q(\varnothing|\bm s)$, where $\tilde q(\varnothing|\bm s)$ is even in $\bm s$. Therefore, reassigning $\varnothing$ to the outcome $a$ can adjust the weights $\mu_a$ without changing the Bloch vectors $\vec z_a$, thereby compensating for the $\mc L_v$-dependence of the encoding map.

Second, we bound the weights $\tilde\mu_a=\sum_{\bm s}p(\bm s)\tilde q(a|\bm s)$. In Eq.~\eqref{eq:weights-D}, the coefficients $c_{a0}$ and $c_{akl}$ of $\tilde q(a|\bm s)$ are fixed, and only the numbers $D(\theta_{kl})$ depend on $\mc L_v$, each linearly. Inserting in each term the bound of Lemma~\ref{lem:D-bounds} (or $0\leq D(\theta_{kl})\leq1$) that makes it largest gives a number $\bar\mu_a$ with $\tilde\mu_a\leq\bar\mu_a$ for every $\mc L_v$.

Third, we fix target weights $\mu_a\geq\bar\mu_a$ with $\sum_a\mu_a=1$, as required for a pseudo-POVM. Such targets exist if and only if $\sum_a\bar\mu_a\leq1$, so the first step must choose $\tilde q(a|\bm s)$ with this property.

Finally, given $\mc L_v$, Alice reports $\varnothing$ as $a$ with probability $r_a$, so that her decoding map is
\begin{equation*}
 q(a|\bm s)=\tilde q(a|\bm s)+r_a\tilde q(\varnothing|\bm s),\qquad a=1,\ldots,4.
\end{equation*}
By Eq.~\eqref{eq:readout}, the Bloch vectors $\vec z_a$ of $q(a|\bm s)$ are those of $\tilde q(a|\bm s)$, since $\tilde q(\varnothing|\bm s)$ is even, while the weights of $q(a|\bm s)$ are $\tilde\mu_a+r_a\mu_\varnothing$, with $\mu_\varnothing=\sum_{\bm s}p(\bm s)\tilde q(\varnothing|\bm s)$. These weights equal the targets for $r_a=(\mu_a-\tilde\mu_a)/\mu_\varnothing$. These $r_a$ are nonnegative since $\tilde\mu_a\leq\bar\mu_a\leq\mu_a$, and sum to one since $\sum_a\tilde\mu_a+\mu_\varnothing=1$ (if $\mu_\varnothing=0$, then $\tilde\mu_a=\mu_a$ already). Since only the $r_a$ depend on $\mc L_v$, the list $\msf B$ with elements $B_a=\mu_a\mbb1+\vec z_a\cdot\vec\sigma$ satisfies $\msf B\in\mc B=\bigcap_{\mc L_v}\mc B(\mc L_v),$ where the intersection runs over all $\mc L_v$. Appendices~\ref{app:caps-proof} and~\ref{app:frames} give such $\tilde q(a|\bm s)$, $\tilde q(\varnothing|\bm s)$, and $\mu_a$ for Lemmas~\ref{lem:caps} and~\ref{lem:finite}.

\begin{lemmaS}\label{lem:D-bounds}
For every $\mc L_v$, the function $D(\theta)$ of Eq.~\eqref{eq:D} satisfies
\begin{equation}
 D(\pi-\theta)=1-D(\theta),\qquad D(\tfrac{\pi}{ n})\geq\tfrac1 n\quad( n=2,3,\ldots),\qquad D(\tfrac{\pi}{3})\leq\tfrac23.
 \label{eq:D-bounds}
\end{equation}
\end{lemmaS}

\begin{proof}
Given $\omega$, sample a sign $s=\pm1$ for each direction $\hat x$ according to $\widetilde p_A(s|\hat x,\omega)$, independently for different directions. By Eq.~\eqref{eq:D}, two such signs for directions at angle $\theta$ disagree with probability $D(\theta)$, averaged over $\omega$.

\emph{First relation.} By~(S1), the sign for $-\hat x'$ is distributed as minus the sign for $\hat x'$. Replacing $\hat x'$ by $-\hat x'$, which changes the angle to $\pi-\theta$, therefore turns disagreement into agreement.

\emph{Second relation.} Take directions $\hat x_0,\ldots,\hat x_{ n-1}$ on a great semicircle, with $\hat x_k$ at angle $k\pi/ n$ from $\hat x_0$, and sample $s_k=\pm1$ according to $\widetilde p_A(s_k|\hat x_k,\omega)$. Consider the $ n$ events $s_0\neq s_1$, \ldots, $s_{ n-2}\neq s_{ n-1}$, and $s_0=s_{ n-1}$. Each has probability $D(\pi/ n)$: for the first $ n-1$, the two directions are at angle $\pi/ n$; for the last, they are at angle $\pi-\pi/ n$, so by the first relation the two signs agree with probability $1-D(\pi-\frac\pi n)=D(\frac\pi n)$. In every run, at least one of the events occurs: if none of the first $ n-1$ does, all signs are equal, and the last one does. Since the probability that at least one of several events occurs is at most the sum of their probabilities, $1\leq n D(\pi/ n)$.

\emph{Third relation.} Take three directions $\hat x_1,\hat x_2,\hat x_3$ with pairwise angle $\pi/3$, such as $(1,1,0)/\sqrt2$, $(1,0,1)/\sqrt2$, and $(0,1,1)/\sqrt2$, and sample $s_k=\pm1$ according to $\widetilde p_A(s_k|\hat x_k,\omega)$. Each of the three pairs disagrees with probability $D(\pi/3)$, so the average number of disagreeing pairs is $3D(\pi/3)$. Among three signs, two are always equal, so at most two pairs disagree, and $3D(\pi/3)\leq2$.
\end{proof}
\subsection{Decomposition of $\msf N$}\label{app:caps-proof}

Write $N_a=w_a(\mbb1+\hat p_a\cdot\vec\sigma)$ as in Lemma~\ref{lem:caps}. We set $B_a=P_a=0$ if $w_a=0$, and consider only outcomes with $w_a>0$ below. By Eq.~\eqref{eq:twothirds}, $\msf N\in\mc K$ follows from a decomposition $\msf N=\frac13(2\msf B+\msf P)$ with $\msf P,\msf P'=\frac12(\msf B+\msf P)\in\Psim$ and $\msf B\in \mc B$.

\subt{Notation and bounds}
By Eq.~\eqref{eq:caps}, the directions $\hat p_a$ form two caps around $\pm\hat g$, described by the quantities in Table~\ref{tab:caps}.
\begin{table}[h]
\centering
\caption{Quantities describing the two caps of $\msf N$, and their bounds.}
\label{tab:caps}
\begin{tabular*}{\linewidth}{@{\extracolsep{\fill}}lllll@{}}
\toprule
Quantity & Definition & Meaning & Bound & \\
\midrule
$\epsilon_a$ & $\operatorname{sgn}(\hat g\cdot\hat p_a)\in \{\pm1\}$ & cap of outcome $a$ & & \\
$C_\pm$ & $\{a:\epsilon_a=\pm1\}$ & outcomes in the cap around $\pm\hat g$ & & \\
$\hat e$, $m$ & $\sum_{a\in C_\pm}w_a\hat p_a=\pm m\hat e$ & axis and norm of the weighted sums & $\hat g\cdot\hat e\geq(1+h)\sqrt{24/25}$ & \tabeq{eq:bd-axis}\\
$\beta_a$ & $\epsilon_aw_a\hat p_a\cdot\hat e$ & component of $\epsilon_aw_a\hat p_a$ along $\hat e$ & $w_a\ge \beta_a\geq\frac{23}{25}w_a$ & \tabeq{eq:bd-beta}\\
$\vec n_a^\perp$ & $w_a\hat p_a-\epsilon_a\beta_a\hat e$ & component of $w_a\hat p_a$ orthogonal to $\hat e$ & $\|\vec n_a^\perp\|^2\leq\frac{48}{23}\beta_a(w_a-\beta_a)$ & \tabeq{eq:bd-n}\\
$h_\pm$ & $\frac1m\sum_{a\in C_\pm}(w_a-\beta_a)$ & spread of the cap $C_\pm$ & $h_\pm\ge 0$ & \tabeq{eq:bd-hpm}\\
$h$ & $\frac12(h_++h_-)$ & average spread; $2m(1+h)=1$ & $h<\frac1{48}$ & \tabeq{eq:bd-h}\\
\bottomrule
\end{tabular*}
\end{table}

Projecting $\sum_{a\in C_\pm}w_a\hat p_a=\pm m\hat e$ onto $\hat e$ and orthogonally to $\hat e$ gives
\begin{equation}
 \sum_{a\in C_\pm}\beta_a=m,\qquad \sum_{a\in C_\pm}\vec n_a^\perp=\vec0.
 \label{eq:capsums}
\end{equation}
For the bounds, Eq.~\eqref{eq:caps} gives $\epsilon_a\,\hat g\cdot\hat p_a\geq\sqrt{24/25}$, so projecting $\sum_a\epsilon_aw_a\hat p_a=2m\hat e$ onto $\hat g$ gives $\hat g\cdot\hat e\geq\sqrt{24/25}/(2m)=(1+h)\sqrt{24/25}$ and, as $\hat g\cdot\hat e\leq1$, $h\leq\sqrt{25/24}-1<\frac1{48}$. Thus $\hat e$, like each $\epsilon_a\hat p_a$, lies within angle $\arccos\sqrt{24/25}$ of $\hat g$, so $\epsilon_a\hat p_a\cdot\hat e\geq\cos(2\arccos\sqrt{24/25})=\frac{23}{25}$. This gives the bound on $\beta_a$ and, with $\|\vec n_a^\perp\|^2=w^2_a-\beta^2_a$, the bound on $\vec n_a^\perp$.

\subt{Choice of $\msf B$, $\msf P$, and $\msf P'$}
With the constant $\kappa=10\cos\frac{\pi}{12}-9$, which satisfies $0.65<\kappa<\frac23$ and is explained by Eq.~\eqref{eq:B-mixture} below, we take
\begin{equation}
\begin{aligned}
 B_a&=\bigl[w_a+\kappa(h-h_{-\epsilon_a})\beta_a\bigr]\mbb1+\bigl[(1+\kappa h)\epsilon_a\beta_a\hat e+\tfrac{19}{10}\vec n_a^\perp\bigr]\cdot\vec\sigma,\\
 P_a&=\bigl[w_a-2\kappa(h-h_{-\epsilon_a})\beta_a\bigr]\mbb1+\bigl[(1-2\kappa h)\epsilon_a\beta_a\hat e-\tfrac45\vec n_a^\perp\bigr]\cdot\vec\sigma,\\
 P'_a&=\bigl[w_a-\tfrac12\kappa(h-h_{-\epsilon_a})\beta_a\bigr]\mbb1+\bigl[(1-\tfrac12\kappa h)\epsilon_a\beta_a\hat e+\tfrac{11}{20}\vec n_a^\perp\bigr]\cdot\vec\sigma.
\end{aligned}
 \label{eq:cap-family}
\end{equation}
Since $N_a=w_a\mbb1+(\epsilon_a\beta_a\hat e+\vec n_a^\perp)\cdot\vec\sigma$, these satisfy $\msf N=\frac13(2\msf B+\msf P)$ and $\msf P'=\frac12(\msf B+\msf P)$, and each sums to $\mbb1$ by Eq.~\eqref{eq:capsums} and  the definition of $h$.

\subt{Proof that $\msf P,\msf P'\in\Psim$}
We simulate $\msf P$ by a mixture of at most four PVMs along directions close to $\hat e$, together with deterministic outputs. Each PVM pairs an outcome in $C_+$ with one in $C_-$. Specifically, for $a\in C_+$ and $a'\in C_-$, let
\begin{equation}
 \vec v_{aa'}=-\vec v_{a'a}=\frac{\beta_a\beta_{a'}}m\Bigl[(1-2\kappa h)\hat e-\tfrac45\Bigl(\frac{\vec n_a^\perp}{\beta_a}-\frac{\vec n_{a'}^\perp}{\beta_{a'}}\Bigr)\Bigr], \label{eq:vaa}
\end{equation}
and let $\vec v_{aa'}=\vec0$ if $a$ and $a'$ lie in the same cap. By Eq.~\eqref{eq:capsums}, summing over $a'$ in the opposite cap gives the Bloch vector of $P_a$, so
\begin{equation}
 P_a=\sum_{a'\neq a}\bigl(\|\vec v_{aa'}\|\mbb1+\vec v_{aa'}\cdot\vec\sigma\bigr)+\gamma_a\mbb1
 \label{eq:P-mixture}
\end{equation}
for some $\gamma_a$. Thus, provided $\gamma_a\geq0$, we measure along $\vec v_{aa'}$ with probability $2\|\vec v_{aa'}\|$ for each pair $(a,a')\in C_+\times C_-$
, reporting $a$ and $a'$ for outcomes $+1$ and $-1$, respectively, and report $a$ deterministically with probability $\gamma_a$. 

\yujie 
Since $\vec v_{aa'}=\vec0$ for $a'$ in the cap of $a$, the sum in Eq.~\eqref{eq:P-mixture} runs over $a'\in C_{-\epsilon_a}$, and so do all sums over $a'$ below. By Eqs.~\eqref{eq:cap-family} and~\eqref{eq:P-mixture}, $\gamma_a\geq0$ means that $\sum_{a'\in C_{-\epsilon_a}}\|\vec v_{aa'}\|-(1-2\kappa h)\beta_a\leq(w_a-\beta_a)+2\kappa h_{-\epsilon_a}\beta_a$. This holds because
\begin{equation}
\begin{aligned}
 \sum_{a'\in C_{-\epsilon_a}}\|\vec v_{aa'}\|-(1-2\kappa h)\beta_a
 &\leq\frac{(4/5)^2}{2(1-2\kappa h)}\Bigl(\frac{\|\vec n_a^\perp\|^2}{\beta_a}+\frac{\beta_a}{m}\sum_{a'}\frac{\|\vec n_{a'}^\perp\|^2}{\beta_{a'}}\Bigr)\\
 &\leq\frac{24(4/5)^2}{23(1-2\kappa h)}\bigl[(w_a-\beta_a)+h_{-\epsilon_a}\beta_a\bigr]\leq(w_a-\beta_a)+2\kappa h_{-\epsilon_a}\beta_a.
\end{aligned}
 \label{eq:proj-cap}
\end{equation}
The first inequality uses $\vec n_a^\perp\perp\hat e$ and $\sqrt{A^2+x}\leq A+x/(2A)$ with $A=1-2\kappa h$, and then Eq.~\eqref{eq:capsums}, which cancels the cross terms. The second inequality uses Eq.~\eqref{eq:bd-n} and the definition of $h_{-\epsilon_a}$. The third holds because $w_a-\beta_a\geq0$ and $h_{-\epsilon_a}\beta_a\geq0$, by Eqs.~\eqref{eq:bd-beta} and~\eqref{eq:bd-hpm}, and because the coefficient $\frac{24(4/5)^2}{23(1-2\kappa h)}<1<2\kappa$, by Eq.~\eqref{eq:bd-h} and $0.65<\kappa<\frac23$.
\blk

The same construction applies to $\msf P'$ upon replacing $2\kappa$ by $\kappa/2$ and $-4/5$ by $11/20$ in Eqs.~\eqref{eq:vaa} and ~\eqref{eq:proj-cap}. Moreover, after the replacement, the coefficient in Eq.~\eqref{eq:proj-cap} satisfies $\frac{24(11/20)^2}{23(1-\kappa h/2)}<0.32<\kappa/2$, hence, $\msf P'\in \mc P_{\rm sim}$. 

\subt{Proof of $\msf B\in\bigcap_{\mc L_v}\mc B(\mc L_v)$}
Let $(\hat e,\hat e_1,\hat e_2)$ be an orthonormal basis with $\hat e_2\perp\hat g$. Eq.~\eqref{eq:cap-family} decomposes $\msf B$ as
\begin{equation}
\begin{aligned}
 \msf B&=2m(1-9h) \msf T^1+20mh \msf T^2,\\
 T^1_a&=\frac1{2m}\Bigl[\beta_a\mbb1+\Bigl(\epsilon_a\beta_a\hat e+\frac{19 \vec n_a^\perp}{10(1-9h)}\Bigr)\cdot\vec\sigma\Bigr],\\
 T^2_a&=\frac{(w_a-\beta_a)+9h\beta_a+\kappa(h-h_{-\epsilon_a})\beta_a}{20mh} \mbb1+\frac{\cos(\pi/12)}{2m} \epsilon_a\beta_a \hat e\cdot\vec\sigma,
\end{aligned}
 \label{eq:B-mixture}
\end{equation}
while for $h=0$ we have $\msf B=\msf T^1$. Neither $\msf T^1$ nor $\msf T^2$ depends on $\mc L_v$. Below we give two encoding and decoding maps that simulate them for every $\mc L_v$; since $\mc B(\mc L_v)$ is convex, this proves the claim.

\emph{Encoding-decoding map for $\msf T^1$.}---Alice samples $\bm s=(s_0,s_1,s_2)$ according to $p_A(\bm s|\omega)$ for the frame $(\hat e,\hat e_1,\hat e_2)$ and uses the decoding map
\begin{equation}
 q^1(a|\bm s)=\frac{1+\epsilon_as_0}{2m}\Bigl(\beta_a+\frac{19 \vec n_a^\perp\cdot\vec s_\perp}{10(1-9h)}\Bigr),\qquad \vec s_\perp=s_1\hat e_1+s_2\hat e_2.
\end{equation}
Since the frame is orthonormal, $p(\bm s)=\frac18$ for every $\mc L_v$ by Eq.~\eqref{eq:sign-symmetry}, so by Eq.~\eqref{eq:readout} this map simulates $\msf T^1$, provided it is a probability distribution. It sums to one over $a$ by Eq.~\eqref{eq:capsums}, and, as $1+\epsilon_as_0\geq0$, it is nonnegative because
\begin{equation}
 \tfrac{19}{10}|\vec n_a^\perp\cdot\vec s_\perp|=\tfrac{19}{10}w_a|\hat p_a\cdot\vec s_\perp|\leq\tfrac{19}{10}w_a\bigl(|\hat g\cdot\vec s_\perp|+\tfrac{\sqrt2}5\bigr)\leq\tfrac{19}{46}\bigl(\sqrt2+1-24h\bigr)\beta_a\leq(1-9h)\beta_a.
 \label{eq:cap-bounds}
\end{equation}
Here we used $\vec s_\perp\perp\hat e$; that the component of $\hat p_a$ orthogonal to $\hat g$ has norm at most $\frac15$, by Eq.~\eqref{eq:caps}; that $|\hat g\cdot\vec s_\perp|=\sqrt{1-(\hat g\cdot\hat e)^2}\leq\frac15(1-24h)$, by $\hat e_2\perp\hat g$ and the bound on $\hat g\cdot\hat e$ in Table~\ref{tab:caps}; and $w_a\leq\frac{25}{23}\beta_a$.

\emph{Encoding-decoding map for $\msf T^2$.}---For $h>0$, Alice samples $\bm s=(s_+,s_-)$ according to $p_A(\bm s|\omega)$ for the frame $\hat e\cos\frac{\pi}{12}\pm\hat e_1\sin\frac{\pi}{12}$, and we follow the four steps of Appendix~\ref{app:dependence} with $\msf T^2$ in place of $\msf B$. 

First, we fix 
\begin{equation*}
 \tilde q(a|s_\pm)=\frac{\beta_a}{4m}(1+\epsilon_as_+)(1+\epsilon_as_-),\qquad \tilde q(\varnothing|s_\pm)=\frac12(1-s_+s_-),
\end{equation*}
so the outcome is $a$ with probability $\beta_a/m$ if $s_+=s_-=\epsilon_a$, and $\varnothing$ if $s_+\neq s_-$. These probabilities sum to one by Eq.~\eqref{eq:capsums}, and $\tilde q(\varnothing|s_\pm)$ is even. By Eq.~\eqref{eq:readout}, the terms linear in $s_\pm$ give the Bloch vectors $\vec z_a$ of $T^2_a$.

Second, as $p(\bm s)=p(-\bm s)$, the event $s_+=s_-=\epsilon_a$ has probability $\frac12[1-D(\frac\pi6)]$, so $\tilde\mu_a=[1-D(\frac\pi6)]\beta_a/(2m)$ and $\mu_\varnothing=D(\frac\pi6)$. By Lemma~\ref{lem:D-bounds} with $n=6$, $D(\frac\pi6)\geq\frac16$, so $\tilde\mu_a\leq\bar\mu_a=5\beta_a/(12m)$ for every $\mc L_v$.

\yujie 
Third, the targets $\mu_a$ are the weights of $T^2_a$ in Eq.~\eqref{eq:B-mixture}, which sum to one by Eq.~\eqref{eq:capsums} and the definitions of $h_\pm$ and $h$. Since $20mh\,\bar\mu_a=\frac{25}{3}h\beta_a$, they satisfy $\mu_a\geq\bar\mu_a$:
\begin{equation}
\mu_a-\bar\mu_a=\frac{1}{20mh}[(w_a-\beta_a)+\tfrac23h\beta_a+\kappa(h-h_{-\epsilon_a})\beta_a]\geq\frac{1}{20mh}[(w_a-\beta_a)+\bigl(\tfrac23-\kappa\bigr)h\beta_a]\geq0,
 \label{eq:cap-cost}
\end{equation}
where the first inequality uses $h_{-\epsilon_a}\leq2h$, by Eq.~\eqref{eq:bd-hpm}, and the second uses Eq.~\eqref{eq:bd-beta} and $\kappa<\frac23$.
\blk

Finally, given $\mc L_v$, Alice reports $\varnothing$ as $a$ with probability $r_a=(\mu_a-\tilde\mu_a)/D(\frac\pi6)$. By Appendix~\ref{app:dependence}, her decoding map $q^2(a|s_\pm)=\tilde q(a|s_\pm)+r_a\tilde q(\varnothing|s_\pm)$ simulates $\msf T^2$.

The weights $2m(1-9h)$ and $20mh$ in Eq.~\eqref{eq:B-mixture} are nonnegative and add up to $2m(1+h)=1$. This proves $\msf B\in\mc B$, and hence $\msf N\in\mc K$ and is independent of the input model $\mc L_v$.\nobreak\hfill$\square$

\section{Proof of Lemma~\ref{lem:finite}}\label{app:finite}

\subsection{Five parameters and the boxes}\label{app:geom}
\begin{figure*}[t]
    \centering
    \includegraphics[width=0.7\textwidth]{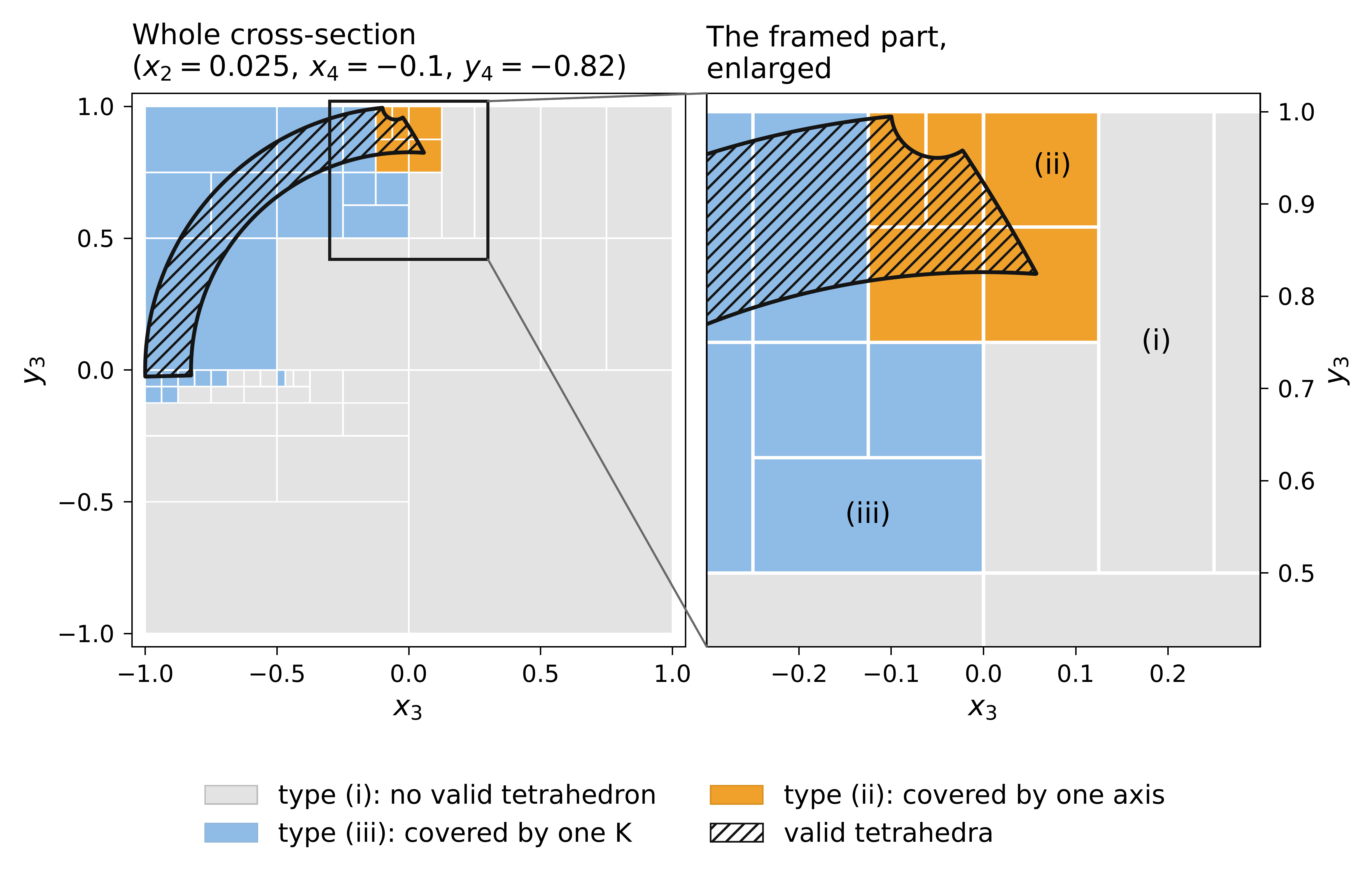}
    \caption{Cross-section of the partition at $x_2=0.025$, $x_4=-0.1$, and $y_4=-0.82$. The right panel enlarges the framed region on the left. Hatching marks the admissible region. Gray boxes (i) contain no admissible tetrahedra. Each orange box (ii) admits a common axis $\hat g$, and each blue box (iii) is covered by a single pseudo-POVM $\msf K$. An \href{https://yujie4phy.github.io/werner-locality-certificate/axis/Werner_explorer.html}{interactive version} for the full five-parameter space is available online~\cite{WernerCertificate2026}.}
    \label{fig:boxes}
\end{figure*}
It suffices to consider active witnesses whose four vectors are the vertices of a tetrahedron containing the origin in its interior, with weights $w_a>0$ such that $\sum_aw_a=1$ and $\sum_aw_a\hat p_a=\vec0$. Every other active witness is a limit of these and is therefore covered as well, since Eqs.~\eqref{eq:caps} and~\eqref{eq:contact} are closed conditions, finitely many pseudo-POVMs are used, and $O(3)$ is compact. Label the vertices so that $w_4=\min_{a}w_{a}$ and
\begin{equation}
 \hat p_1\cdot\hat p_2\leq\hat p_2\cdot\hat p_3\leq\hat p_1\cdot\hat p_3.
 \label{eq:pole-order}
\end{equation}
An orthogonal transformation puts $\hat p_1$ at the north pole and $\hat p_2$ in the $XZ$ plane with positive $X$ component. Then $w_3\hat p_3+w_4\hat p_4$ has zero $Y$ component, so $\hat p_3$ and $\hat p_4$ lie on opposite sides of the $XZ$ plane, and a reflection puts $\hat p_3$ on the side $Y>0$. In stereographic coordinates,
\begin{equation}
\begin{aligned}
 \hat p_1&=(0,0,1),\qquad \hat p_2=\frac{(2x_2, 0, x_2^2-1)}{1+x_2^2},\quad x_2>0,\\
 \hat p_3&=\frac{(2x_3, 1-x_3^2-y_3^2, 2y_3)}{1+x_3^2+y_3^2},\quad x_3^2+y_3^2<1,\qquad \hat p_4=\frac{(2x_4, x_4^2+y_4^2-1, 2y_4)}{1+x_4^2+y_4^2},\quad x_4^2+y_4^2<1.
\end{aligned}
\label{eq:chart4}
\end{equation}

\emph{The starting box.}---Since $w_4\leq1/4$ and $\sum_{a}w_{a}\hat p_{a}=\vec0$, if all three inner products in Eq.~\eqref{eq:pole-order} exceeded $-1/3$, we would have $ \frac19\geq\frac{w_4^2}{(1-w_4)^2}=\Big\|\sum_{a=1}^3\frac{w_{a}\hat p_{a}}{1-w_4}\Big\|^2>\frac43\sum_{a=1}^3\frac{w_{a}^2}{(1-w_4)^2}-\frac13\geq\frac19,$ a contradiction. Hence the smallest inner product
\begin{equation*}
 \hat p_1\cdot\hat p_2=\frac{x_2^2-1}{x_2^2+1}\leq-\frac13 \Longrightarrow  x_2\leq\frac1{\sqrt2}\approx0.707,
\end{equation*}
with equality for the regular tetrahedron. We replace $1/\sqrt2$ by the rational bound $3/4$, so that all box corners are rational, and each disk in Eq.~\eqref{eq:chart4} by the square $[-1,1]^2$ containing it. The certificate thus starts from the box
\begin{equation*}
 (x_2,x_3,y_3,x_4,y_4)\in[0,\tfrac34]\times[-1,1]^4.
\end{equation*}

\emph{The boxes.}---We partition the initial parameter box nonuniformly by recursively bisecting one coordinate interval at a time. Each box is further subdivided until we can certify one of the following conditions (Fig.~\ref{fig:boxes}).

\smallskip\noindent (i) The box contains no admissible tetrahedron, i.e., none satisfying Eqs.~\eqref{eq:pole-order} and~\eqref{eq:chart4} with $\sum_aw_a\hat p_a=\vec0$ and $w_4=\min_a w_a>0$.

\smallskip\noindent (ii) There exists a single unit vector $\hat g$ for which Eq.~\eqref{eq:caps} holds throughout the box, so that Lemma~\ref{lem:caps} applies to every admissible tetrahedron in the box.

\smallskip\noindent (iii) A single pseudo-POVM $\msf K\in\mc K$ covers the entire box. For the $\msf K$ assigned to this box, we verify that the polynomials obtained from Eq.~\eqref{eq:contact} are concave (Appendix~\ref{app:boxes}). It therefore suffices to check Eq.~\eqref{eq:contact} at every corner for this same $\msf K$.

\smallskip
The resulting partition consists of $10{,}455$ boxes, of which $5{,}044$ are of type~(i), $563$ of type~(ii), and $4{,}848$ of type~(iii). The latter are covered by $2{,}645$ distinct pseudo-POVMs, each of which may cover several boxes.

\subsection{Construction and certification of the pseudo-POVMs}\label{app:frames}\label{app:boxes}

For each box of type~(iii), the certificate~\cite{WernerCertificate2026} stores a pseudo-POVM $\msf K=\frac13(2\msf B+\msf P)$ satisfying Eq.~\eqref{eq:contact} throughout the box. Here we construct the decoding map simulating $\msf B$ and state the checks certifying $\msf K\in\mc K$.

\subt{Seven frames}
Every $\msf B$ is built from the seven reference frames in Table~\ref{tab:frames}, each with a fixed decoding map $\tilde q$ that has the extra outcome $\varnothing$, as in Appendix~\ref{app:dependence}. Frames~1--6 use $N=2$ or $3$ coplanar directions $\hat d_k=(\cos\phi_k,\sin\phi_k,0)$ and the decoding map
\begin{equation}
 \tilde q(k|\bm s)=\tfrac14(1+s_k)(1-s_{k+1}),\quad k=1,\ldots,N,\qquad \tilde q(\varnothing|\bm s)=1-\sum_{k=1}^N\tilde q(k|\bm s),
 \label{eq:cycle-decoder}
\end{equation}
with $s_{N+1}=s_1$: Alice outputs the unique $k$ with $s_k=1$ and $s_{k+1}=-1$, or $\varnothing$ when all signs agree, so $\tilde q(\varnothing|\bm s)$ is even in $\bm s$. By Eqs.~\eqref{eq:readout} and~\eqref{eq:weights-D}, outcome $k$ simulates the operator
\begin{equation}
 \tfrac12D(\theta_k)\mbb1+\tfrac14(\hat d_k-\hat d_{k+1})\cdot\vec\sigma,
 \label{eq:frame-element}
\end{equation}
where $\hat d_{N+1}=\hat d_1$ and $\theta_k$ is the angle between $\hat d_k$ and $\hat d_{k+1}$. Unlike the Bloch vector, the weight $\frac12D(\theta_k)$ depends on $\mc L_v$, so we bound it using Lemma~\ref{lem:D-bounds}. For $\theta_k=\pi-\pi/ n$ with $ n\in\{2,3,4,6,12\}$, i.e., $90^\circ$, $120^\circ$, $135^\circ$, $150^\circ$, and $165^\circ$, the first two relations in Eq.~\eqref{eq:D-bounds} give $\frac12D(\theta_k)=\frac12[1-D(\frac\pi n)]\leq\frac12(1-\frac1 n)$. For $\theta_k=60^\circ$, the third relation gives $\frac12D(\frac\pi3)\leq\frac13$. We denote the resulting upper bound on the weight of outcome $k$, valid for every $\mc L_v$, by $\bar\mu_k^{\,\mathrm{ref}}$ and list its values in Table~\ref{tab:frames}. Frame~7 is an orthonormal frame $(\hat e_1,\hat e_2,\hat e_3)$ with $\tilde q(k|\bm s)$ given by Eq.~\eqref{eq:elementary-decoder} and $\tilde q(\varnothing|\bm s)=0$. It simulates the four operators in Eq.~\eqref{eq:nonphysical}, whose weights equal $\frac14$ for every $\mc L_v$, so $\bar\mu_k^{\,\mathrm{ref}}=\frac14$.

\begin{table}[h]
\centering
\caption{Directions and weight bounds of the seven encoding frames. Frames~1--6 use coplanar directions $\hat d_k=(\cos\phi_k,\sin\phi_k,0)$, where $\theta_k$ is the angle between $\hat d_k$ and $\hat d_{k+1}$. In every symmetric model, outcome $k$ has weight at most $\bar\mu_k^{\,\mathrm{ref}}$.}
\label{tab:frames}
\begin{tabular}{llll}
\toprule
Encoding Frame \qquad & Directions $\phi_k$ \qquad & Angles $\theta_k$ \qquad & Weight bounds $\bar\mu_k^{\,\mathrm{ref}}$\\
\midrule
1 & $0^\circ$, $150^\circ$ & $150^\circ$, $150^\circ$ & $5/12$, $5/12$\\
2 & $0^\circ$, $165^\circ$ & $165^\circ$, $165^\circ$ & $11/24$, $11/24$\\
3 & $0^\circ$, $120^\circ$, $240^\circ$ & $120^\circ$, $120^\circ$, $120^\circ$ & $1/3$, $1/3$, $1/3$\\
4 & $0^\circ$, $90^\circ$, $225^\circ$ & $90^\circ$, $135^\circ$, $135^\circ$ & $1/4$, $3/8$, $3/8$\\
5 & $0^\circ$, $90^\circ$, $210^\circ$ & $90^\circ$, $120^\circ$, $150^\circ$ & $1/4$, $1/3$, $5/12$\\
6 & $0^\circ$, $60^\circ$, $210^\circ$ & $60^\circ$, $150^\circ$, $150^\circ$ & $1/3$, $5/12$, $5/12$\\
7 & orthonormal $(\hat e_1,\hat e_2,\hat e_3)$ & --- & $1/4$, $1/4$, $1/4$, $1/4$\\
\bottomrule
\end{tabular}
\end{table}

\subt{Rotating and mixing the frames}
To construct $\msf B$, Alice mixes rotated copies of the reference frames. With probability $p_j$, she uses the $j$th copy, obtained by applying an orthogonal transformation to the directions of one of the frames, and assigns each of its outcomes $k\neq\varnothing$ to an outcome $a$ of $\msf B$. Several outcomes may be assigned to the same $a$. With probability $1-\sum_jp_j$, she outputs $\varnothing$ directly. The mixture is found numerically for each $\msf B$ and then rounded to rational probabilities and orthogonal transformations. Each transformation is specified by an integer quaternion and an overall sign, so its matrix is exactly orthogonal with rational entries.

The transformation acts on the Bloch vectors and leaves the weights unchanged. Thus the Bloch vector $\vec z_a$ of $B_a$ is the sum of the transformed Bloch vectors assigned to $a$, weighted by $p_j$. Before $\varnothing$ is reassigned, the corresponding weight satisfies $\tilde\mu_a\leq\bar\mu_a$, where $\bar\mu_a$ is the sum of $p_j\bar\mu_k^{\,\mathrm{ref}}$ over the same assignments. If $\sum_a\mu_a=1$ and $\bar\mu_a\leq\mu_a$ for every $a$, Alice reassigns $\varnothing$ in proportion to the deficits $\mu_a-\tilde\mu_a$, as in Appendix~\ref{app:dependence}. Only these probabilities depend on $\mc L_v$, while the resulting $B_a=\mu_a\mbb1+\vec z_a\cdot\vec\sigma$ are the same for every symmetric model. Hence $\msf B\in\mc B$.

\subt{Verification and box tests}
For each stored decomposition, the verifier \texttt{axis/verify.py} in Ref.~\cite{WernerCertificate2026} checks that the weights of $\msf B$ and $\msf P$ each sum to one and that $p_j\geq0$, $\sum_jp_j\leq1$, and $\bar\mu_a\leq\mu_a$ for all $a$, so that $\msf B\in\mc B$. It then checks that Eq.~\eqref{eq:P-mixture} holds with $\gamma_a\geq0$ for both $\msf P$ and $\msf P'=\frac12(\msf B+\msf P)$, with vectors $\vec v_{aa'}=-\vec v_{a'a}$ given by the certificate, so that $\msf P,\msf P'\in\Psim$. Hence $\msf K\in\mc K$.

For boxes of type~(i), rational interval bounds, sharpened where needed by monotonicity or convexity, exclude all tetrahedra satisfying Eqs.~\eqref{eq:pole-order} and~\eqref{eq:chart4} together with $\sum_aw_a\hat p_a=\vec0$ and $w_4=\min_aw_a>0$. The verifier also uses $\hat p_2\cdot\hat p_3<0$, which follows from these conditions: otherwise, Eq.~\eqref{eq:pole-order} gives $\hat p_1\cdot\hat p_3\geq0$, so $w_4^2\geq w_3^2+\|w_1\hat p_1+w_2\hat p_2\|^2>w_3^2$, a contradiction.

For type~(ii), the verifier checks $\epsilon_a\hat g\cdot\hat p_a\geq\sqrt{24/25}$ with a single axis $\hat g$ and fixed signs $\epsilon_a$ throughout the box. For type~(iii), it checks Eq.~\eqref{eq:contact} for the assigned $\msf K$. If $K_4=0$, the fourth inequality holds with equality. In both cases, we multiply the difference between the left- and right-hand sides by the positive denominator of $\hat p_a$ in Eq.~\eqref{eq:chart4}. This preserves its sign and gives a polynomial of degree at most two without mixed terms. The verifier checks that for the chosen axis and signs or the chosen $\msf K$, all quadratic coefficients are nonpositive. Each polynomial is therefore concave. Since every point of the box is a convex combination of its corners, nonnegativity at the corners implies nonnegativity throughout the box. Each inequality involves only the coordinates of its own direction, so it suffices to test the pole, the two endpoints for $\hat p_2$, and four corners each for $\hat p_3$ and $\hat p_4$.

All checks use rational arithmetic. The sines and cosines of the directions in Table~\ref{tab:frames} are approximated with absolute error less than $2\times10^{-40}$, and every inequality involving them must hold with a margin larger than the resulting error. The error bounds are given in the guide in Ref.~\cite{WernerCertificate2026}.

\subsection{The programs}

The \texttt{axis/} directory of Ref.~\cite{WernerCertificate2026} contains the certificate, the program \texttt{verify.py} that checks it, and the program \texttt{generate.py} that rebuilds it from the partition into boxes stored in \texttt{partition.json}. The certificate \texttt{proof.json.gz}, stored as Base64 text in \texttt{proof.json.gz.b64}, records how the starting box is bisected into the $10{,}455$ boxes, an integer vector along $\hat g$ and the signs $\epsilon_a$ for each of the $563$ boxes of type~(ii), and the decompositions of the $2{,}645$ pseudo-POVMs $\msf K$ covering the $4{,}848$ boxes of type~(iii). Running \texttt{python3 verify.py} performs all checks of Appendix~\ref{app:frames} using only the Python standard library.
\end{document}